\documentclass{ifacconf}
\usepackage{amsmath, amssymb}
\usepackage{mathtools}
\usepackage{natbib}
\usepackage{booktabs}
\usepackage{array}
\usepackage{alltt}
\usepackage{url}
\usepackage{graphicx}
\usepackage{xcolor}
\usepackage{tikz}
\usepackage{enumitem}
\usetikzlibrary{positioning,arrows.meta}
\allowdisplaybreaks
\makeatletter
\gdef\th@definition{\upshape
  \def\@begintheorem##1##2{\item[\hskip\labelsep
    {\theorem@headerfont ##1\ ##2.}]}%
  \def\@opargbegintheorem##1##2##3{\item[\hskip\labelsep
    {\theorem@headerfont ##1\ ##2.}]{\upshape(##3).}\ }}
\makeatother

\makeatletter
\def\section{\@startsection{section}{1}{\z@}{3pt minus 1pt}{2pt minus 1pt}{\centering}}
\def\@textbottom{\vskip 0pt plus 12pt}
\makeatother
\newtheorem{theorem}{Theorem}
\newtheorem{lemma}{Lemma}
\newtheorem{definition}{Definition}
\newtheorem{example}{Example}

\newenvironment{items}{\begin{list}{}{\setlength{\leftmargin}{1.35em}\setlength{\labelwidth}{1.15em}%
  \setlength{\labelsep}{0.2em}\setlength{\itemsep}{0pt}\setlength{\parsep}{0pt}\setlength{\topsep}{1pt}%
  \setlength{\partopsep}{0pt}\setlength{\itemindent}{0pt}}}{\end{list}}

\newcommand{\NN}{\mathbb{N}}
\newcommand{\RR}{\mathbb{R}}
\newcommand{\Xf}{X_{\mathrm{f}}}
\newcommand{\Vf}{V_{\mathrm{f}}}
\newcommand{\kf}{\kappa_{\mathrm{f}}}
\newcommand{\bu}{\mathbf{u}}
\newcommand{\bv}{\mathbf{v}}
\newcommand{\bq}{\mathbf{q}}
\newcommand{\bw}{\mathbf{w}}
\newcommand{\Tset}{\mathcal{T}}
\newcommand{\Sset}{\mathcal{S}}
\newcommand{\WTC}{\mathrm{WTC}}

\newcommand{\weblink}[1]{\pdfstartlink attr{/Border[0 0 0]} user{/Subtype/Link/A<</S/URI/URI(#1)>>}\url{#1}\pdfendlink}
\newcommand{\pfsketch}{\textit{Proof (sketch).}\ }
\newcommand{\qedsym}{\hfill$\square$}
\newcommand{\rev}[1]{#1}
\begin{document}
\begin{frontmatter}

\title{Rethinking Terminal Conditions in Model Predictive Control with Lean Verification}

\author[MPI]{Arash Bahari Kordabad}
\author[MPI]{Rupak Majumdar}
\author[MPI]{Sadegh Soudjani}
\author[MPI]{Ali Taheri}

\address[MPI]{Max Planck Institute for Software Systems, 67663 Kaiserslautern, Germany (e-mail: \{arashbk, rupak, sadegh, ataheri\}@mpi-sws.org).}

\begin{abstract}
\looseness=-1 Recursive feasibility and cost descent are basic guarantees of model predictive control (MPC). The classical terminal condition, which requires a terminal control law, is sufficient but not necessary for these guarantees. We define the feasible descent property as recursive feasibility and cost descent from every admissible input sequence, up to an arbitrarily small cost margin. We introduce a family of horizon conditions, each sufficient for the feasible descent property. Each horizon condition requires that extending a given horizon by one step does not increase the optimal value at states reachable in a given number of steps. The classical terminal condition implies all the horizon conditions. The family includes a weak terminal condition that does not require a terminal control law. For standard MPC, we show which horizon condition is necessary and sufficient. If MPC commits to inputs of the previous plan and re-optimizes the other inputs, a stronger horizon condition is necessary and sufficient. We determine all implications between the horizon conditions. All theorems are proved in LeanMPC, the first library dedicated to MPC theory in the Lean~4 proof assistant. 
\end{abstract}

\begin{keyword}
Model predictive control, Lean, proof assistants, recursive feasibility, AI agents.
\end{keyword}

\end{frontmatter}

\section{Introduction}
\label{sec:intro}

Model predictive control (MPC) solves a finite-horizon optimal control problem at every sampling instant and applies only the first input of the optimal solution to the system~\citep{rawlings2017model}. A \emph{plan} is a sequence of inputs over the horizon, and the final predicted state is the \emph{terminal state} of the plan. A plan is \emph{admissible} if the inputs and the predicted states satisfy the constraints and the terminal state lies in a given terminal set.

\looseness=-1 MPC relies on two guarantees: recursive feasibility and cost descent. Recursive feasibility means that if an admissible plan exists at the current step, an admissible plan exists at the next step. Cost descent means that the total cost of the plan decreases at every step by at least the stage cost of the applied input. For suitable costs, cost descent yields convergence to a target state~\citep{scokaert1999suboptimal}. We combine both guarantees in what we call the \emph{feasible descent property}: after the first input of any admissible plan, the next state has an admissible plan whose total cost is lower by at least the stage cost of that input, up to an arbitrarily small margin. The margin is needed since the optimization may not attain the optimal value.

The feasible descent property is classically derived from a terminal control law, that is, a feedback law on the terminal set~\citep{mayne2000constrained}. On the terminal set, the terminal control law must satisfy the constraints, render the set invariant, and decrease the terminal cost at every step by at least the stage cost. We call these requirements the \emph{classical terminal condition}, which is sufficient but not necessary for the feasible descent property. Sufficiency holds since removing the first input of an admissible plan and appending an input of the terminal control law yields the required plan. Work on MPC without terminal conditions~\citep{grune2017nonlinear} provides stability conditions, such as a long enough horizon~\citep{primbs2000feasibility} under controllability assumptions~\citep{boccia2014stability}. For recursive feasibility alone,~\citet{kerrigan2000robust} derives a necessary and sufficient condition.

Applying the first input of an admissible plan with horizon $N$ leaves a plan with horizon $N-1$. The feasible descent property requires a new admissible plan with horizon $N$ that costs no more than the shorter plan, up to the margin. We show that the feasible descent property at horizon $N$ is equivalent to the \emph{exact condition} that the optimal value at horizon $N$ does not exceed the optimal value at horizon $N-1$ at every state reachable in one step under the constraints. The exact condition requires no terminal control law and, once satisfied at one horizon, holds at every larger horizon. A relaxed form of the exact condition suffices for descent by a fraction of the stage cost along an optimal plan~\citep{grune2008infinite}. However, the exact condition is hard to check, since two optimal values must be compared at all reachable states. Even for linear MPC, testing recursive feasibility under optimal plans leads to a bilevel program~\citep{lofberg2012oops}.

We therefore introduce a \emph{weak terminal condition}, which implies the feasible descent property and is based on a one-step inequality between stage and terminal costs. More precisely, at every terminal state of an admissible plan, there must be an input that satisfies the constraints, keeps the next state in the terminal set, and decreases the terminal cost by at least the stage cost, up to an arbitrarily small margin. Since the input may change with the margin and is required only at terminal states of admissible plans, the weak terminal condition is weaker than the classical terminal condition and can hold even when no terminal control law exists. The weak terminal condition and the exact condition belong to a larger family, the \emph{horizon conditions}, which are sufficient for the feasible descent property. Each horizon condition requires that extending a given horizon by one step does not increase the optimal value at states reachable from some initial state in a given number of steps under the constraints. The classical terminal condition implies all horizon conditions. We determine which implications between horizon conditions hold and provide a finite-state counterexample for every other implication.

The horizon conditions extend directly to \emph{MPC with committed inputs}, providing the exact conditions for a scheme that keeps the next few inputs of the previous plan and re-optimizes the remaining inputs, for example, to compensate for computation delay~\citep{findeisen2004computational}. For each horizon, the number of kept inputs determines which horizon condition is necessary and sufficient and which are only sufficient for the feasible descent property of the scheme. The necessary and sufficient condition is the exact condition above if no input is kept and the weak terminal condition if all inputs are kept. Keeping more inputs requires a stronger condition. Furthermore, we show that under the respective condition, suboptimal plans yield convergence for suitable costs and summable optimization errors. All theorems hold for deterministic systems with general constraints, without assuming continuity, compactness or the existence of minimizers.

We prove every theoretical result in Lean~4~\citep{demoura2021lean} with the mathematical library Mathlib~\citep{mathlib2020}. Lean is a proof assistant that checks every step of a proof by computer. The Lean proofs form LeanMPC, to our knowledge the first Lean library dedicated to MPC theory. Earlier formal verification of MPC addresses the optimization code~\citep{cohen2020verification} and, in Lean, the classical terminal condition~\citep{helsel2026ctrl}. Machine-checked proofs matter here because our results cover empty input sets and infinite optimal values, where errors in proofs on paper are easy to miss. Indeed, writing the proofs in Lean revealed that two of our original statements were false for an empty input set, and we corrected both statements. AI agents wrote the Lean proofs, and the authors checked all statements.

Section~\ref{sec:setting} defines the problem and the horizon conditions, and Section~\ref{sec:t1} determines all implications between horizon conditions and derives the exact condition at every horizon. Section~\ref{sec:t2} extends the exact condition to MPC with committed inputs. Section~\ref{sec:lean} presents LeanMPC, and Section~\ref{sec:case} applies the results to a two-tank system for which the classical terminal condition fails, the weak terminal condition holds from horizon eight onward, and the feasible descent property holds from horizon two onward.

\section{Setting and horizon conditions}
\label{sec:setting}

An MPC \emph{problem} $P=(X,U,f,Z,\ell,\Vf,\Xf)$ consists of sets $X$ and $U$ of states and inputs, dynamics $f:X\times U\to X$, a constraint set $Z\subseteq X\times U$, a stage cost $\ell:X\times U\to\RR$, a terminal cost $\Vf:X\to\RR$ and a terminal set $\Xf\subseteq X$. The deterministic system is $x^+=f(x,u)$, and a pair $(x,u)\in Z$ is an \emph{admissible transition} from $x$ to $f(x,u)$. For a horizon $N\ge1$, a state $x\in X$ and a plan $\bu=(u_0,\dots,u_{N-1})\in U^N$, the predicted states are $\varphi_0(x,\bu)=x$ and $\varphi_{i+1}(x,\bu)=f(\varphi_i(x,\bu),u_i)$ for $0\le i\le N-1$. The plan is \emph{admissible} at $x$, written $\bu\in A_N(x)$, if $(\varphi_i(x,\bu),u_i)\in Z$ for $0\le i\le N-1$ and $\varphi_N(x,\bu)\in\Xf$. Its \rev{total} cost and the optimal value are
\begin{subequations}
    \begin{align}
J_N(x,\bu)&=\Vf(\varphi_N(x,\bu))+\sum_{i=0}^{N-1}\ell(\varphi_i(x,\bu),u_i),\label{eq:cost}\\V_N(x)&=\inf_{\bu\in A_N(x)}J_N(x,\bu)\in[-\infty,+\infty],\label{eq:value}
    \end{align}
\end{subequations}
with $\inf\emptyset=+\infty$. The infimum need not be attained, and $V_N(x)<+\infty$ if and only if $x$ lies in the feasible set $X_N=\{x\in X:A_N(x)\ne\emptyset\}$. For the horizon $0$, the only plan is the empty plan, admissible at $x$ if and only if $x\in\Xf$, with the cost $\Vf(x)$; hence $V_0=\Vf$ on $\Xf$, $V_0=+\infty$ elsewhere, and $X_0=\Xf$. MPC with horizon $N\ge1$ measures the state $x_k$ at every time $k$, computes a plan in $A_N(x_k)$, optimal or not, and applies its first input. The \emph{reach sets} are $R_0=X$ and $R_{b+1}=\{f(x,u):x\in R_b,\ (x,u)\in Z\}$, and $R=R_1$ is the set of states that an admissible transition reaches. A map $\kf:X\to U$ is a \emph{terminal \rev{control} law}\rev{, or terminal law for short,} on $S\subseteq X$ if every $x\in S$ satisfies
\begin{subequations}
\begin{align}
&(x,\kf(x))\in Z, \label{eq:T1}\\
&f(x,\kf(x))\in\Xf, \label{eq:T2}\\
&\ell(x,\kf(x))+\Vf(f(x,\kf(x)))\le\Vf(x). \label{eq:T3}
\end{align}
\end{subequations}
Thus, the terminal law satisfies the constraints by~\eqref{eq:T1}, \rev{keeps the next state in the terminal set} by~\eqref{eq:T2}, and\rev{, by~\eqref{eq:T3}, decreases the terminal cost by at least the stage cost}. A terminal law on $\Xf$ \rev{enables} the shift argument of MPC. After the first input of $\bu\in A_N(x)$, the shifted plan~\citep[eq.~(2.26)]{rawlings2017model}
\begin{equation}\label{eq:shift}
\bu^+=\bigl(u_1,\dots,u_{N-1},\kf(\varphi_N(x,\bu))\bigr)
\end{equation}
is admissible at $f(x,u_0)$ by~\eqref{eq:T1} and~\eqref{eq:T2} at the terminal state $\varphi_N(x,\bu)$, and it costs at most $J_N(x,\bu)-\ell(x,u_0)$ by~\eqref{eq:T3}. The argument uses~\eqref{eq:T1}--\eqref{eq:T3} only at terminal states of admissible plans, and these lie in $\Xf\cap R_N$.

\begin{definition}\label{def:shift}
\begin{items}
\item[(a)] For $N\ge1$, the \emph{\rev{feasible descent property}} $\rev{F_N}$ holds if for all $x\in X$, $\bu\in A_N(x)$ and $\delta>0$ some $\bv\in A_N(f(x,u_0))$ satisfies $J_N(f(x,u_0),\bv)\le J_N(x,\bu)-\ell(x,u_0)+\delta$.
\item[(b)] The \emph{weak terminal condition} $\WTC_N$ holds if for all $y\in\Xf\cap R_N$ and $\delta>0$ some $v\in U$ satisfies $(y,v)\in Z$, $f(y,v)\in\Xf$ and $\ell(y,v)+\Vf(f(y,v))\le\Vf(y)+\delta$.
\item[\rev{(c)}] The \emph{classical terminal \rev{condition}} (CTC) \rev{holds} if a terminal law exists on $\Xf$~\citep[Assumption~\rev{2.14(a)}]{rawlings2017model}.
\end{items}
\end{definition}
\rev{Thus,} $\rev{F_N}$ implies \rev{recursive feasibility} for every admissible plan, and its cost bound \rev{yields} cost descent\rev{, up to the arbitrarily small margin $\delta$}. Under the CTC, the shifted plan~\eqref{eq:shift} \rev{serves as $\bv$ in (a)} with $\delta=0$. The weak terminal condition relaxes~\eqref{eq:T1}--\eqref{eq:T3} in three ways. It is required only at the terminal states reached in $N$ steps, it relaxes~\eqref{eq:T3} by $\delta$, and it requires no terminal law, since $v$ may depend on $\delta$.

\begin{definition}\label{def:rungs}
For $a,b\in\NN$, the \emph{horizon condition} $\Lambda(a,b)$ holds if $V_{a+1}(s)\le V_a(s)$ for all $s\in R_b$.
\end{definition}

The condition $\Lambda(a,b)$ compares the optimal values at the consecutive horizons $a$ and $a+1$ on the states reached in $b$ steps. \rev{We index it by the pair $(a,N)$ with the total horizon $N=a+b$. Let $\Omega=\{(a,N)\in\NN^2:a\le N\}$ be the set of these pairs, ordered componentwise, that is, $(a,N)\le(a',N')$ if $a\le a'$ and $N\le N'$. The set $\Tset(P)=\{(a,N)\in\Omega:\Lambda(a,N-a)\}$ collects the horizon conditions that hold in $P$. A set $\Sset\subseteq\Omega$ is an \emph{upper set} if it is upward closed, that is, if $(a,N)\in\Sset$ and $(a,N)\le(a',N')\in\Omega$ imply $(a',N')\in\Sset$.}

\begin{lemma}\label{lem:ladder}
\begin{items}
\item[(a)] $\Lambda(a,b)\Rightarrow\Lambda(a,b+1)$, and $\Lambda(a,b)\Rightarrow\Lambda(a+1,b-1)$ if $b\ge1$. Hence $\Tset(P)$ is an \rev{upper set}.
\item[(b)] For $N\ge1$, $(N-1,N)\in\Tset(P)$ iff $\rev{F_N}$, and $(0,N)\in\Tset(P)$ iff $\WTC_N$. For $a\in\NN$, $(a,a)\in\Tset(P)$ iff $V_{a+1}\le V_a$ on $X$.
\item[(c)] For $N\ge1$, a terminal law on $\Xf\cap R_N$ implies $\WTC_N$. Conversely, if $\WTC_N$ holds, the infimum of $\ell(y,v)+\Vf(f(y,v))$ over $(y,v)\in Z$ with $f(y,v)\in\Xf$ is attained for every $y\in\Xf\cap R_N$, and some map $X\to U$ exists, then there is a terminal law on $\Xf\cap R_N$. The converse holds in particular if $U$ is finite and nonempty.
\end{items}
\end{lemma}

\pfsketch (a) The first claim holds since $R_{b+1}\subseteq R_b$. The second follows from the Bellman equation $V_{a+1}(s)=\inf_{(s,u)\in Z}[\ell(s,u)+V_a(f(s,u))]$, which holds in the extended reals, at states $s\in R_{b-1}$, whose successors lie in $R_b$. (b) A plan $\bu\in A_N(x)$ consists of an admissible transition $(x,u_0)$ and a continuation that is admissible at $f(x,u_0)$ for the horizon $N-1$ and costs $J_N(x,\bu)-\ell(x,u_0)$, and every $y\in R$ is such a successor; so $\rev{F_N}$ states $V_N\le V_{N-1}$ on $R$. The other claims follow from $V_0=+\infty$ outside $\Xf$ and $R_0=X$. (c) Choose an attaining input at every $y\in\Xf\cap R_N$ and any input elsewhere.\qedsym

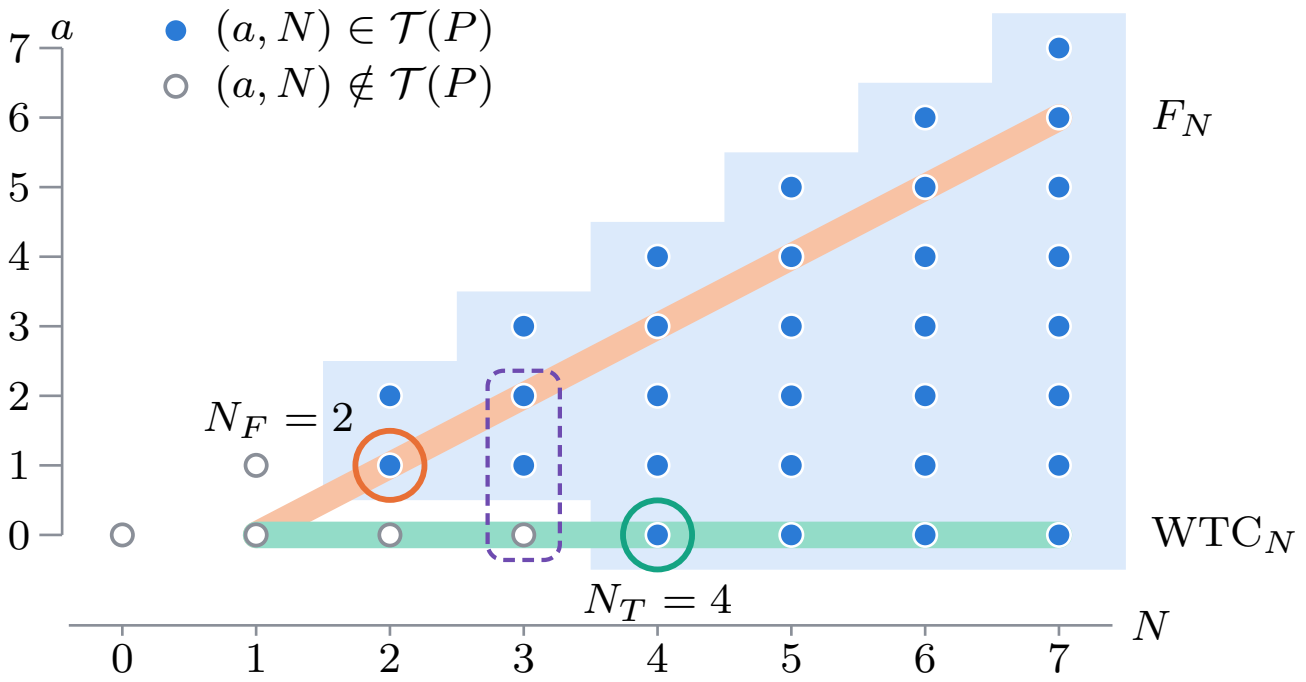
\begin{figure}[t]
\centering
% Fig. 1 drawn with TikZ. Preamble needs \usepackage{tikz}.
% Drawn at its printed size, one column wide: x sets the width, y the height. No \resizebox.
\definecolor{fOneBlue}{HTML}{2B7BD6}%
\definecolor{fOneShade}{HTML}{DCEAFB}%
\definecolor{fOneOrange}{HTML}{E86F35}%
\definecolor{fOneOrangeL}{HTML}{F8C2A4}%
\definecolor{fOneGreen}{HTML}{14A383}%
\definecolor{fOneGreenL}{HTML}{93DCC8}%
\definecolor{fOneGray}{HTML}{8A8F98}%
\definecolor{fOnePurple}{HTML}{6E4BB0}%
\begin{tikzpicture}[x=0.885cm, y=0.46cm, font=\small]
  % the up-set T(P): row a is filled from N = a + beta_a on, beta = (4,1,0,0,...)
  \fill[fOneShade] (3.5,-0.5) -- (7.5,-0.5) -- (7.5,7.5) -- (6.5,7.5) -- (6.5,6.5) -- (5.5,6.5)
    -- (5.5,5.5) -- (4.5,5.5) -- (4.5,4.5) -- (3.5,4.5) -- (3.5,3.5) -- (2.5,3.5) -- (2.5,2.5)
    -- (1.5,2.5) -- (1.5,0.5) -- (3.5,0.5) -- cycle;
  % feasible descent properties F_N and weak terminal conditions WTC_N
  \draw[fOneOrangeL, line width=5pt, line cap=round] (1,0) -- (7,6);
  \draw[fOneGreenL, line width=5pt, line cap=round] (1,0) -- (7,0);
  % the elements (a,N) of Omega with N <= 7
  \foreach \N in {0,...,7} {
    \foreach \a in {0,...,\N} {
      \pgfmathtruncatemacro{\fOneB}{\a==0 ? 4 : (\a==1 ? 1 : 0)}
      \pgfmathtruncatemacro{\fOneIn}{(\N-\a >= \fOneB) ? 1 : 0}
      \ifnum\fOneIn=1
        \filldraw[fill=fOneBlue, draw=white, line width=0.5pt] (\N,\a) circle (2.2pt);
      \else
        \filldraw[fill=white, draw=fOneGray, line width=0.7pt] (\N,\a) circle (2.0pt);
      \fi
    }
  }
  % committed inputs: the column of Omega at N = 3 (Theorem 2)
  \draw[fOnePurple, line width=0.8pt, dash pattern=on 2.2pt off 1.4pt, rounded corners=3pt]
    (2.73,-0.36) rectangle (3.27,2.36);
  % onsets
  \draw[fOneOrange, line width=1.1pt] (2,1) circle (6.5pt);
  \draw[fOneGreen, line width=1.1pt] (4,0) circle (6.5pt);
  \node[above left, inner sep=1pt] at (1.78,1.30) {$\rev{N_F}=2$};
  \node[below, inner sep=1pt] at (4,-0.62) {$N_T=4$};
  \node[right] at (7.55,6) {$\rev{F_N}$};
  \node[right] at (7.55,0) {$\mathrm{WTC}_N$};
  % axes
  \draw[fOneGray, line width=0.5pt] (-0.4,-1.3) -- (7.4,-1.3);
  \foreach \N in {0,...,7} {
    \draw[fOneGray, line width=0.5pt] (\N,-1.3) -- (\N,-1.45);
    \node[below, inner sep=1.5pt, font=\footnotesize] at (\N,-1.45) {$\N$};
  }
  \node[right, inner sep=2pt] at (7.45,-1.3) {$N$};
  \draw[fOneGray, line width=0.5pt] (-0.45,0) -- (-0.45,7);
  \foreach \a in {0,...,7} {
    \draw[fOneGray, line width=0.5pt] (-0.62,\a) -- (-0.45,\a);
    \node[left, inner sep=1.5pt, font=\footnotesize] at (-0.62,\a) {$\a$};
  }
  \node[above, inner sep=1.5pt] at (-0.45,7) {$a$};
  % legend
  \filldraw[fill=fOneBlue, draw=white, line width=0.5pt] (0.4,7.25) circle (2.2pt);
  \node[right, inner sep=2pt, font=\footnotesize] at (0.6,7.25) {$(a,N)\in\mathcal{T}(P)$};
  \filldraw[fill=white, draw=fOneGray, line width=0.7pt] (0.4,6.45) circle (2.0pt);
  \node[right, inner sep=2pt, font=\footnotesize] at (0.6,6.45) {$(a,N)\notin\mathcal{T}(P)$};
\end{tikzpicture}%
%
\vspace{-2mm}
\caption{The order $\Omega$ for $N\le7$ and the \rev{upper set} $\Tset(P)$ (filled) of a digraph problem with $\rev{N_F}=2$ and $N_T=4$ (circled), from Theorem~\ref{thm:t1}(d). Its profile is $\beta(P)=(4,1,0,0,\ldots)$, and row $a$ is filled from $N=a+\beta_a(P)$ on. Elements $(N-1,N)$ next to the diagonal are \rev{the exact conditions for $F_N$}, elements $(0,N)$ on the bottom row are \rev{the conditions} $\WTC_N$, the CTC \rev{implies} $(0,0)$, and the dashed column \rev{shows} the conditions for committed inputs at $N=3$. }
\label{fig:omega}
\end{figure}

In terms of $\Omega$, the CTC \rev{implies} $V_1\le V_0$ on $X$, which is the least element $(0,0)$ of $\Omega$, and hence every horizon condition. The \rev{exact condition for $F_N$} is the element $(N-1,N)$ next to the diagonal, and the weak terminal condition at $N$ is the element $(0,N)$ on the bottom row (Fig.~\ref{fig:omega}). \rev{The element $(a,N)$ is sufficient for $F_M$ at every $M\ge\max(N,a+1)$, since $(a,N)\le(M-1,M)$, but only $(M-1,M)$ is also necessary in every problem (Theorem~\ref{thm:t1}(c)).} The column of $\Omega$ at $N$, from $(N-1,N)$ down to $(0,N)$, contains the exact conditions for MPC with committed inputs (Section~\ref{sec:t2}).

\section{Completeness and exact conditions}
\label{sec:t1}
\looseness=-1 \rev{We show} that every \rev{upper set} of $\Omega$ is the set of horizon conditions that hold in some finite system, which rules out implications beyond the order of $\Omega$, and we compare from which horizon on the \rev{feasible descent property} and the weak terminal condition hold. The \emph{profile} of $P$ is $\beta_a(P)=\min\{b:\Lambda(a,b)\}\in\NN\cup\{\infty\}$, and a map $\beta:\NN\to\NN\cup\{\infty\}$ is \emph{admissible} if $\beta_a<\infty$ implies $\beta_{a+1}\le\max(\beta_a-1,0)$. By Lemma~\ref{lem:ladder}(a), $\Lambda(a,b)$ holds if and only if $b\ge\beta_a(P)$, so the profile describes $\Tset(P)$ row by row. The \emph{onsets} are $\rev{N_F}=\min\{N\ge1:\rev{F_N}\}$ and $N_T=\min\{N\ge1:\WTC_N\}$, with $\min\emptyset=\infty$. A \emph{digraph problem} $P(V,E,T)$ has a finite set $V=X=U$, $f(x,u)=u$, $Z=E\subseteq V\times V$, $\Xf=T$ and $\ell=\Vf=0$; its \rev{admissible} plans are walks that end in $T$, so \rev{$V_N$ is $0$ on $X_N$} and $+\infty$ elsewhere.

\begin{theorem}\label{thm:t1}
\begin{items}
\item[(a)] For every problem $P$, $\beta(P)$ is admissible and $\Tset(P)=\{(a,N)\in\Omega:N-a\ge\beta_a(P)\}$. The maps $\beta\mapsto\{(a,N)\in\Omega:N-a\ge\beta_a\}$ and $\Sset\mapsto(a\mapsto\min\{N-a:(a,N)\in\Sset\})$ are inverse bijections between the admissible profiles and the \rev{upper sets}.
\item[(b)] Every \rev{upper set} of $\Omega$, including $\emptyset$ and $\Omega$, is $\Tset(P)$ for some finite digraph problem $P$.
\item[(c)] For $(a,N),(a',N')\in\Omega$, the following are equivalent: $(a,N)\le(a',N')$; $(a,N)\in\Tset(P)\Rightarrow(a',N')\in\Tset(P)$ for every problem $P$; the same for every finite digraph problem.
\item[(d)] $\rev{N_F}\le N_T$, and $\rev{N_F}=1$ iff $N_T=1$. For $N\ge1$, $\rev{F_N}$ holds iff $N\ge \rev{N_F}$, and $\WTC_N$ holds iff $N\ge N_T$. Every pair $1\le p\le q\le\infty$ with $p=1\Rightarrow q=1$ is $(\rev{N_F},N_T)$ of a finite digraph problem. For finite digraph problems, $\WTC_N$ holds iff a terminal law on $\Xf\cap R_N$ exists.
\item[(e)] $E1=P(\{c,z\},\{(c,c),(c,z),(z,c)\},\{z\})$ has $\Tset(E1)=\{(a,N)\in\Omega:a\ge1\}$, $\rev{N_F}=2$ and $N_T=\infty$. For every $N\ge1$, $z\in\Xf\cap R_N$, and no input satisfies the constraint~\eqref{eq:T1} and the invariance condition~\eqref{eq:T2} at $z$; the plan $(z)\in A_1(c)$ leaves $X_1=\{c\}$. Every problem with one state has $\rev{N_F}\in\{1,\infty\}$.
\end{items}
\end{theorem}

\pfsketch (a) follows from Lemma~\ref{lem:ladder}(a). The core is (b). In a digraph problem all costs vanish, so $\Lambda(a,b)$ holds iff every $s\in R_b\cap X_a$ lies in $X_{a+1}$. For integers $0\le x\le M$ and $\iota\in\{0,1\}$, the \emph{path gadget} $G(x,M,\iota)$ has the vertices $v_0,\dots,v_M,w,r$, the edges $v_d\to v_{d-1}$ \rev{for $d\ge1$}, $v_d\to w$ for $d>x$, loops at $w$ and $r$, and $r\to v_M$ if $\iota=1$, and $T=\{v_0,w\}$. Counting the steps \rev{yields} $\Lambda(a,b)\Leftrightarrow\neg\bigl(a\le x\wedge(\iota=1\vee a+b\le M)\bigr)$, since the only possible failure is at $v_a$, which reaches $T$ in exactly $a$ steps. For admissible $\beta\not\equiv\infty$, let $K$ be the least $a$ with $\beta_a=0$; the disjoint union over $i<K$ of $G(i,i+\beta_i-1,0)$ if $\beta_i<\infty$ and of $G(i,i,1)$ if $\beta_i=\infty$ satisfies $\Lambda(a,b)\Leftrightarrow b\ge\beta_a$, by admissibility. The profile $\beta\equiv\infty$ is realized by the 2-cycle $0\rightleftarrows1$ with $T=\{0\}$. For (c), apply (b) to $\{(a',N')\in\Omega:(a,N)\le(a',N')\}$; for (d), realize $\{(a,N)\in\Omega:(p\le a+1\wedge p\le N)\vee q\le N\}$.\qedsym

Theorem~\ref{thm:t1} shows that \rev{Lemma~\ref{lem:ladder}(a) yields all implications between the horizon conditions}, since every implication between them that is not an instance of the order of $\Omega$ fails for some finite system. Since $(0,N)\le(N-1,N)$, $\WTC_N$ implies $\rev{F_N}$ \rev{at} every horizon $N\ge1$, \rev{so} $\rev{N_F}\le N_T$ in (d). Hence, the weak terminal condition is the stronger requirement, and $E1$ has the \rev{feasible descent property} at every horizon $N\ge2$ without the weak terminal condition at any horizon. For design, \rev{if $\WTC_N$ fails at the chosen horizon, another horizon condition can be checked, since $F_N$} can hold although no terminal law exists on the reached terminal states at any horizon, as in $E1$.

\label{sec:t3}

\rev{We now characterize} the \rev{feasible descent property} at every horizon by the optimal values at two consecutive horizons.

\begin{theorem}\label{thm:t3}
\begin{items}
\item[(a)] For every $N\ge1$, $\rev{F_N}$ holds if and only if $V_N(y)\le V_{N-1}(y)$ for every $y\in R$.
\item[(b)] For every $N\ge1$, if $V_N(y)\le V_{N-1}(y)$ for every $y\in R$, then $V_{N+1}(x)\le V_N(x)$ for every $x\in X$. Hence $\rev{F_N}$ implies $\rev{F_M}$ for every $M\ge N$.
\item[(c)] For every $N\ge1$, $V_1(y)\le V_0(y)$ for every $y\in R_N$ if and only if $\WTC_N$ holds, and then $\rev{F_M}$ holds for every $M\ge N$. In particular, $\WTC_1$ holds if and only if $\rev{F_N}$ holds at every horizon $N\ge1$. If the CTC \rev{holds}, then, at every horizon $N\ge1$, $V_N(x)\le V_{N-1}(x)$ for every $x\in X$ and $V_N(x)\le\Vf(x)$ for every $x\in\Xf$.
\end{items}
\end{theorem}

\pfsketch The inequality $V_N\le V_{N-1}$ on $R$ is $\Lambda(N-1,1)$, and $V_1\le V_0$ on $R_N$ is $\Lambda(0,N)$. Hence (a) and the first claim of (c) are Lemma~\ref{lem:ladder}(b), and Lemma~\ref{lem:ladder}(a) \rev{yields} $\Lambda(N-1,1)\Rightarrow\Lambda(N,0)$, which is (b). Since $\Tset(P)$ is an \rev{upper set}, $(N-1,N)\le(M-1,M)$ and $(0,N)\le(M-1,M)$ \rev{yield} the implications to $\rev{F_M}$, and $\rev{F_1}$ and $\WTC_1$ are both the element $(0,1)$. The CTC \rev{implies} $V_1\le V_0$ on $X$, which means $(0,0)\in\Tset(P)$, hence $(a,a)\in\Tset(P)$ for every $a\in\NN$, and $V_N\le V_0=\Vf$ on $\Xf$ follows by induction.\qedsym

Thus, the \rev{feasible descent property} at \rev{horizon} $N$ is decided by $V_N\le V_{N-1}$ at the reached states, and once it holds, it holds at every larger horizon. \rev{The condition} $\WTC_1$ is this comparison for $N=1$, which is why it \rev{implies the feasible descent property} at every horizon; the CTC \rev{implies} the same comparison on all of $X$. The weak terminal condition can hold although no terminal law exists on $\Xf$.

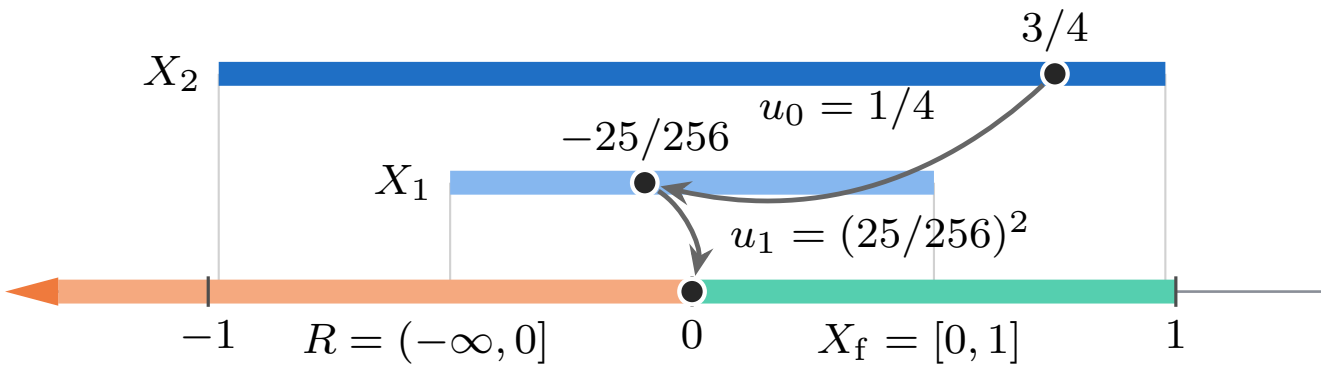
\begin{figure}[t]
\centering
% Fig. 2 drawn with TikZ. Preamble needs \usepackage{tikz} and \usetikzlibrary{arrows.meta}.
% Drawn at its printed size, one column wide: x sets the width, y the height. No \resizebox.
\definecolor{fTwoR}{HTML}{F5A97F}%
\definecolor{fTwoRdark}{HTML}{EF7A3D}%
\definecolor{fTwoXf}{HTML}{55CFAF}%
\definecolor{fTwoXone}{HTML}{86B7EF}%
\definecolor{fTwoXtwo}{HTML}{1F6FC5}%
\definecolor{fTwoGray}{HTML}{8A8F98}%
\begin{tikzpicture}[x=3.2cm, y=0.72cm, font=\small]
  \pgfmathsetmacro{\fTwoC}{sqrt(0.25+1/sqrt(2))}% X_2 = [-c, c]
  % guide lines from the ends of X_1 and X_2 to the axis
  \draw[black!18, line width=0.4pt] (-\fTwoC,0) -- (-\fTwoC,2) (\fTwoC,0) -- (\fTwoC,2)
    (-0.5,0) -- (-0.5,1) (0.5,0) -- (0.5,1);
  % axis
  \draw[fTwoGray, line width=0.5pt] (-1.38,0) -- (1.3,0);
  % R = (-infinity, 0] and X_f = [0, 1]
  \draw[fTwoR, line width=4.5pt] (-1.31,0) -- (0,0);
  \fill[fTwoRdark] (-1.42,0) -- (-1.31,0.13) -- (-1.31,-0.13) -- cycle;
  \draw[fTwoXf, line width=4.5pt] (0,0) -- (1,0);
  \foreach \x/\l in {-1/-1, 0/0, 1/1} {
    \draw[black!70, line width=0.6pt] (\x,-0.14) -- (\x,0.14);
    \node[below, text=black, font=\footnotesize, inner sep=2pt] at (\x,-0.16) {$\l$};
  }
  \node[below, inner sep=2pt] at (-0.55,-0.16) {$R=(-\infty,0]$};
  \node[below, inner sep=2pt] at (0.47,-0.16) {$X_{\mathrm{f}}=[0,1]$};
  % X_2 and X_1
  \draw[fTwoXtwo, line width=4.5pt] (-\fTwoC,2) -- (\fTwoC,2);
  \draw[fTwoXone, line width=4.5pt] (-0.5,1) -- (0.5,1);
  \node[left, inner sep=3pt] at (-\fTwoC,2) {$X_2$};
  \node[left, inner sep=3pt] at (-0.5,1) {$X_1$};
  % the plan (1/4, (25/256)^2) from 3/4
  \draw[-{Stealth[length=2mm,width=1.6mm]}, line width=0.9pt, black!60, shorten <=3pt, shorten >=3pt]
    (0.75,2) to[bend left=28] (-25/256,1);
  \draw[-{Stealth[length=2mm,width=1.6mm]}, line width=0.9pt, black!60, shorten <=3pt, shorten >=3pt]
    (-25/256,1) to[bend left=35] (0,0);
  \node at (0.32,1.68) {$u_0=1/4$};
  \node[right] at (0.04,0.52) {$u_1=(25/256)^2$};
  \foreach \p in {(0.75,2), (-25/256,1), (0,0)}
    \filldraw[fill=black!85, draw=white, line width=0.8pt] \p circle (2.4pt);
  \node[above, inner sep=4pt] at (0.75,2) {$3/4$};
  \node[above, inner sep=4pt] at (-25/256,1) {$-25/256$};
\end{tikzpicture}%
%
\vspace{-2mm}
\caption{The reached states $R$, the terminal set $\Xf$ and the feasible sets $X_1\subsetneq X_2$ of Example~\ref{ex:1}, and the plan $\bigl(\frac14,(\frac{25}{256})^2\bigr)\in A_2(\frac34)$, which moves $\frac34\in X_2$ to $-\frac{25}{256}\in X_1$ and then to $0\in\Xf$. }
\label{fig:ex1}
\end{figure}

\begin{example}\label{ex:1}
Consider $x^+=-(x^2-u)^2$, with $X=\RR$, $U=[0,\tfrac14]$, $Z=X\times U$, $\ell(x,u)=u^2$, $\Vf(x)=0$, and $\Xf=[0,1]$. No terminal law exists on $\Xf$ since $f(1,u)=-(1-u)^2\le-\tfrac{9}{16}<0$ for every $u\in U$, violating~\eqref{eq:T2}. Nevertheless, $\WTC_1$ holds. Since $f(x,u)\le0$ and every $y\le0$ is reached by $u=0$ and $x=(-y)^{1/4}$, we have $R=(-\infty,0]$ and $\Xf\cap R=\{0\}$. At $y=0$, the input $v=0$ \rev{yields} $f(0,0)=0\in\Xf$ and $\ell(0,0)+\Vf(f(0,0))=0=\Vf(0)$. Thus, by Theorem~\ref{thm:t3}(c), the \rev{feasible descent property} holds for every $N\ge1$. Indeed, every $\bu\in A_N(x)$ has $\varphi_N(x,\bu)=0$, and $\bv=(u_1,\dots,u_{N-1},0)$ \rev{achieves the descent} with zero margin. The feasible sets also expand with the horizon \rev{$N\ge1$}. For $N=1$, feasibility requires $u=x^2\le\tfrac14$, \rev{so} $X_1=[-\tfrac12,\tfrac12]$. For $N=2$, feasibility requires $(x^2-u)^2\le\tfrac12$ for some $u\in U$, \rev{and} $X_2\!=\![-\sqrt{1/4\!+\!1/\sqrt2},\sqrt{1/4\!+\!1/\sqrt2}]$. Hence, $X_1\subsetneq X_2$ (Fig.~\ref{fig:ex1}).
\end{example}

For $\ell=0$ and $\Vf=0$, $\rev{F_N}$ is \rev{recursive feasibility for every admissible plan, and the condition in Theorem~\ref{thm:t3}(a) is} $R\cap X_{N-1}\subseteq X_N$. Since every $y\in R\cap X_{N-1}$ is reached from $X_N$ by one admissible transition, this is the condition of~\citet[Cor.~6.1]{kerrigan2000robust} for separate state and input constraints and equal control and prediction horizons. \rev{Similarly}, the feasible sets are nested, $\Xf=X_0\subseteq X_1\subseteq X_2\subseteq\cdots$, if and only if $\Xf$ is control invariant\rev{, that is, every $y\in\Xf$ has some $v\in U$ with $(y,v)\in Z$ and $f(y,v)\in\Xf$}; the sufficiency is shown in~\citet[Prop.~2.10(b)]{rawlings2017model}. Theorem~\ref{thm:t1}(c) also shows that Theorem~\ref{thm:t3} cannot be sharpened in two natural ways. Since $(N,N+1)\not\le(N-1,N)$ and $(N-1,N)\not\le(N-1,N-1)$, the second statement of (b) cannot be reversed, and $R$ cannot be replaced by $X$ in (a). \rev{An example of both is the} digraph problem $P(\{0,1,2,3\},\{(0,0),(1,2),(2,0),(3,1)\},\{0,1\})$. Its sets are $R=\{0,1,2\}$, $X_1=\{0,2,3\}$ and $X_2=\{0,1,2\}$, so $\rev{F_2}$ holds, $\rev{F_1}$ fails since $V_1(1)=+\infty>V_0(1)=0$ with $1\in R$, and $V_2(3)=+\infty>V_1(3)=0$ with $3\notin R$. The first statement of Theorem~\ref{thm:t3}(b) is the induction step of the proof of~\citet[Prop.~2.18]{rawlings2017model}, where the monotonicity of the optimal value in the horizon serves to derive its descent along an optimal plan, and the last statement of Theorem~\ref{thm:t3}(c) is this proposition without continuity, compactness and minimizers.

\section{Committed inputs}
\label{sec:t2}
In this section, we let MPC keep some inputs of its previous plan\rev{, for example, because they are applied while the next plan is still being computed~\citep{findeisen2004computational}. We} show that \rev{exactly one horizon condition, determined by the horizon and the number of kept inputs, is necessary and sufficient for the feasible descent property when these inputs are kept}. Let $a\in\NN$, $b\ge1$ and $N=a+b$. After applying $u_0$, MPC keeps the next $b-1$ inputs $u_1,\dots,u_{b-1}$ of its plan and re-optimizes the last $a+1$ inputs. For $b=1$, this is standard MPC, which re-optimizes the whole plan, and for $b=N$ only the appended input is chosen. The \emph{warm class} of $\bu\in A_N(x)$ is $W_b(x,\bu)=\{\bv\in A_N(f(x,u_0)):v_i=u_{i+1},\ i\le b-2\}$, and $B_b(x,\bu)=\inf_{\bv\in W_b(x,\bu)}J_N(f(x,u_0),\bv)$. For $\varepsilon_k>0$, a \emph{$b$-warm $\varepsilon$-sequence} consists of $\bu^0\in A_N(x_0)$, $x_{k+1}=f(x_k,u^k_0)$ and $\bu^{k+1}\in W_b(x_k,\bu^k)$ with $J_N(x_{k+1},\bu^{k+1})\le B_b(x_k,\bu^k)+\varepsilon_k$.

\begin{theorem}\label{thm:t2}
\begin{items}
\item[(a)] $\Lambda(a,b)$ holds iff for all $x$, $\bu\in A_N(x)$ and $\delta>0$ some $\bv\in W_b(x,\bu)$ satisfies $J_N(f(x,u_0),\bv)\le J_N(x,\bu)-\ell(x,u_0)+\delta$.
\item[(b)] If $\Lambda(a,b)$ holds, every $b$-warm $\varepsilon$-sequence satisfies $J_N(x_{k+1},\bu^{k+1})\le J_N(x_k,\bu^k)-\ell(x_k,u^k_0)+\varepsilon_k$. If moreover $\ell,\Vf\ge0$ and $\sum_k\varepsilon_k<\infty$, then $\sum_k\ell(x_k,u^k_0)<\infty$, and $\sigma(x_k)\to0$ for every $\sigma:X\to[0,\infty)$ with $\sigma\le\ell$ on $Z$.
\item[(c)] If $\Lambda(a,b)$ holds and $V_{a+1}>-\infty$ on $R_b$ (for instance if $\ell,\Vf\ge0$ or $U$ is finite), such sequences exist from every $x_0\in X_N$.
\item[(d)] If $\Lambda(a,b)$ fails, some $x\in X_N$ and $\bu\in A_N(x)$ have $W_b(x,\bu)=\emptyset$, or for some $\eta>0$ all $\bv\in W_b(x,\bu)$ satisfy $J_N(f(x,u_0),\bv)\ge J_N(x,\bu)-\ell(x,u_0)+\eta$.
\item[(e)] $\Lambda(N-b,b)\Rightarrow\Lambda(N-b',b')$ for $1\le b'\le b$. \rev{The condition $\Lambda(N-b,b)$ is equivalent to $F_N$ for $b=1$ and to $\WTC_N$ for $b=N$.}
\end{items}
\end{theorem}

\pfsketch Let $s=\varphi_b(x,\bu)\in R_b$ and $\bq=(u_b,\dots,u_{N-1})$. The warm class is $(u_1,\dots,u_{b-1},\bw)$ with $\bw\!\in \!A_{a+1}(s)$; hence $B_b(x,\bu)\!=\!C\!+\!V_{a+1}(s)$ and $J_N(x,\bu)\!-\!\ell(x,u_0)\!=\!C\!+\!J_a(s,\bq)$ with $C\!=\!\sum_{i=1}^{b-1}\ell(\varphi_i(x,\bu),u_i)$. Every $s\in R_b$ and every $\bq\in A_a(s)$ arise in this way, which \rev{proves} (a) and (d); (b) and (c) follow by induction and summation, and (e) from Lemma~\ref{lem:ladder}.\qedsym

Thus, (a) is the \rev{feasible descent property} within the warm class, (b) is the descent of MPC with the tolerance $\varepsilon_k$ of the solver, (c) \rev{ensures} the existence of such sequences, and (d) shows that the condition cannot be weakened, since if $\Lambda(a,b)$ fails, \rev{then for some admissible plan, no plan in the warm class} achieves the descent up to \rev{a small enough} margin. Each committed input moves the exact condition one step down the column of $\Omega$ at $N$, from \rev{the element} $(N-1,N)$ to the weak terminal condition $(0,N)$ \rev{when the whole remaining plan is kept}. In $E1$ with $N=2$, \rev{the condition holds for $b=1$ and fails for $b=2$}, since from $c$ the plan $(c,z)$ has an empty warm class. Each horizon condition $\Lambda(a,b)$ compares $V_a$ and $V_{a+1}$ on $R_b$, and checking it on an outer approximation of $R_b$ suffices. \rev{Checking} $\WTC_N$ \rev{involves} only the one-step problem of the CTC on $\Xf\cap R_N$. For linear systems with polyhedral sets and convex quadratic costs, \rev{checking $\Lambda(a,b)$ amounts to solving} a bilevel program like the recursive feasibility test of~\citet{lofberg2012oops}; for nonlinear systems, an exact check \rev{requires} global optimization. Accepting any plan in the warm class with cost at most $J_N(x_k,\bu^k)-\ell(x_k,u^k_0)+\varepsilon_k$ \rev{ensures} the descent of Theorem~\ref{thm:t2}(b), and by Theorem~\ref{thm:t2}(a) such a plan exists \rev{if} $\Lambda(a,b)$ holds.

\section{Machine-checked proofs}
\label{sec:lean}\label{sec:agents}

\begin{figure*}[t]
\centering
\resizebox{0.9\textwidth}{!}{\endlinechar=-1 \input{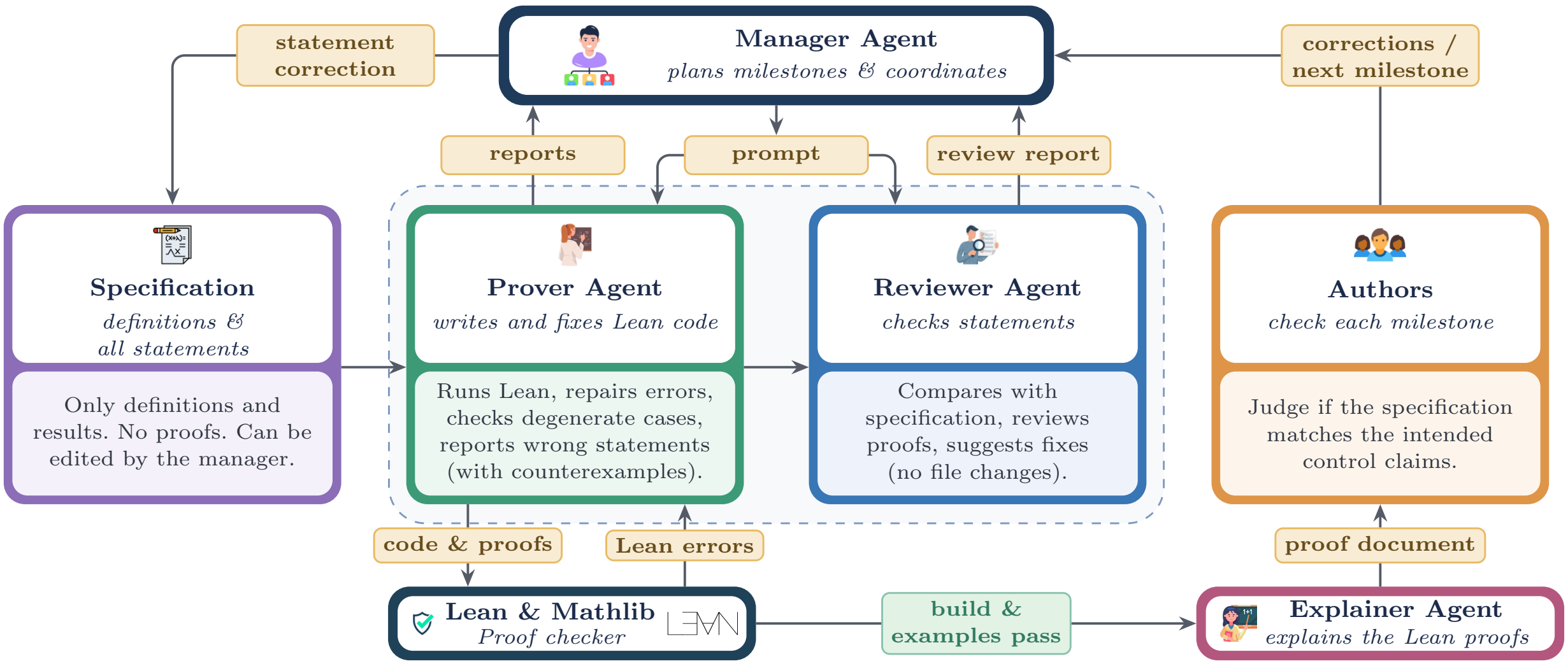}}%
\vspace{-2mm}
\caption{The agentic pipeline that formalized the MPC theory.}
\label{fig:agents}
\vspace{-2mm}
\end{figure*}
LeanMPC builds with Lean~4.36.0 and Mathlib~4.36.0, and every result and worked example of Sections~\mbox{\ref{sec:setting}--\ref{sec:t2}} is proved in it. Its repository, \weblink{https://github.com/a-taheri/LeanMPC}, lists the Lean declaration of every result and provides the agents for proving other theorems.

The formalization was developed with assistance from Claude through four AI agents, supervised by the authors (Fig.~\ref{fig:agents}). It starts from a binding statements-only specification that \rev{lists} the MPC definitions and results. No agent may weaken or specialize a statement, and only the manager may amend statements shown to be false\rev{, with the authors' approval}. The manager divides the work into milestones covering related MPC results and examples and writes the prompts for the prover and reviewer. The prover checks degenerate cases, writes the Lean proofs and repairs them until the module builds. For false statements, it proves a corrected version with the weakest additional hypothesis and a counterexample to the original. The formalization thus found two statements false when $U=\emptyset\ne X$, including the existence of a terminal law in Lemma~\ref{lem:ladder}(c); both now assume that some map $X\to U$ exists. The reviewer works in a separate session without modifying files and compares every Lean statement with the specification. Its corrections are applied before the next milestone. Finally, the explainer documents the proofs so that the authors can check the formalization without fluency in Lean. Their corrections go through the manager to the prover or lead to amendments of the specification. The authors thus check whether the specification expresses the intended MPC claims.
\section{Case study}
\label{sec:case}
\begin{figure}[t]
\centering
% Fig. 4 (case study) drawn with TikZ. Preamble needs \usepackage{tikz}.
% Drawn at its printed size, one column wide: x sets the width, y the height. No \resizebox.
\definecolor{fFourBlue}{HTML}{2B7BD6}%
\definecolor{fFourShade}{HTML}{DCEAFB}%
\definecolor{fFourF}{HTML}{E4572E}%
\definecolor{fFourXf}{HTML}{14A383}%
\begin{tikzpicture}[x=1.37cm, y=0.92cm, font=\small]
  \fill[fFourShade] (0.25,0.25) rectangle (4.7461,5.5611);
  \fill[fFourF!85] plot coordinates {(5.9976,1.5965) (6.0000,6.0000) (4.5936,6.0000) (4.7278,5.7844) (4.8811,5.5160) (5.1159,5.0560) (5.2166,4.8356) (5.3603,4.4858) (5.5328,3.9923) (5.5328,3.9779) (5.5520,3.9300) (5.5520,3.9156) (5.6286,3.6665) (5.7101,3.3454) (5.8059,2.8950) (5.8059,2.8710) (5.8395,2.7129) (5.8826,2.4542) (5.8826,2.4254) (5.8922,2.3919) (5.8922,2.3631) (5.9018,2.3296) (5.9401,2.0325) (5.9449,2.0277) (5.9449,1.9942) (5.9593,1.9223) (5.9593,1.8887) (5.9689,1.8504) (5.9832,1.7067) (5.9928,1.6683) (5.9976,1.5965)} -- cycle;
  \draw[fFourXf, line width=0.6pt, dash pattern=on 2.2pt off 1.6pt] plot coordinates {(5.9993,1.5980) (5.9073,1.7838) (5.8112,1.9611) (5.7034,2.1440) (5.5877,2.3250) (5.4644,2.5037) (5.3336,2.6800) (5.1956,2.8534) (5.0506,3.0237) (4.8988,3.1907) (4.7406,3.3540) (4.5825,3.5074) (4.4122,3.6627) (4.2363,3.8136) (4.0549,3.9598) (3.8685,4.1011) (3.6772,4.2372) (3.4815,4.3679) (3.2817,4.4930) (3.0781,4.6123) (2.8709,4.7255) (2.6607,4.8325) (2.4477,4.9332) (2.2323,5.0272) (2.0148,5.1146) (1.7956,5.1950) (1.5751,5.2685) (1.3622,5.3324) (1.1401,5.3918) (0.9179,5.4439) (0.6957,5.4885) (0.4741,5.5257) (0.2534,5.5553)};
  \draw[black!45, line width=0.5pt] plot coordinates {(6.0000,6.0000) (4.7753,6.0000) (3.6826,5.8679) (2.7231,5.6162) (1.8980,5.2564) (1.2092,4.7989) (0.6594,4.2534) (0.2534,3.6282) (0.2500,2.9275) (0.2500,2.3220) (0.4623,1.8101) (0.6820,1.4773) (0.8164,1.2825) (0.8937,1.1681) (0.9379,1.1004) (0.9634,1.0601) (0.9783,1.0360) (0.9870,1.0216) (0.9922,1.0130)};
  \foreach \p in {(6.0000,6.0000), (4.7753,6.0000), (3.6826,5.8679), (2.7231,5.6162), (1.8980,5.2564), (1.2092,4.7989), (0.6594,4.2534), (0.2534,3.6282), (0.2500,2.9275), (0.2500,2.3220), (0.4623,1.8101), (0.6820,1.4773), (0.8164,1.2825), (0.8937,1.1681), (0.9379,1.1004), (0.9634,1.0601), (0.9783,1.0360), (0.9870,1.0216), (0.9922,1.0130)} \fill[black!70] \p circle (0.9pt);
  \draw[fFourBlue, line width=0.5pt] plot coordinates {(6.0000,6.0000) (5.7753,6.0000) (5.5737,5.9768) (5.3932,5.9349) (5.2321,5.8780) (5.0884,5.8094) (4.9605,5.7322) (4.8469,5.6487) (4.7461,5.5611) (4.6568,5.4713) (4.5779,5.3807) (4.5081,5.2907) (4.4464,5.2022) (4.3921,5.1162) (4.3442,5.0331) (4.3021,4.9535) (4.2650,4.8777) (4.2324,4.8061) (4.2038,4.7386) (4.1786,4.6753) (4.1565,4.6163) (4.1372,4.5614) (4.1202,4.5105) (4.1053,4.4635) (4.0922,4.4202) (4.0807,4.3805) (4.0707,4.3440) (4.0619,4.3107) (4.0542,4.2803) (4.0474,4.2526) (4.0415,4.2274) (4.0363,4.2046) (4.0318,4.1839) (4.0278,4.1651) (4.0244,4.1481) (4.0213,4.1328) (4.0187,4.1190) (4.0163,4.1066) (4.0143,4.0954) (4.0125,4.0853) (4.0109,4.0763) (4.0096,4.0682) (4.0084,4.0609) (4.0073,4.0543) (4.0064,4.0485) (4.0056,4.0432)};
  \foreach \p in {(6.0000,6.0000), (5.7753,6.0000), (5.5737,5.9768), (5.3932,5.9349), (5.2321,5.8780), (5.0884,5.8094), (4.9605,5.7322), (4.8469,5.6487), (4.7461,5.5611), (4.6568,5.4713), (4.5779,5.3807), (4.5081,5.2907), (4.4464,5.2022), (4.3921,5.1162), (4.3442,5.0331), (4.3021,4.9535), (4.2650,4.8777), (4.2324,4.8061), (4.2038,4.7386), (4.1786,4.6753), (4.1565,4.6163), (4.1372,4.5614), (4.1202,4.5105), (4.1053,4.4635), (4.0922,4.4202), (4.0807,4.3805), (4.0707,4.3440), (4.0619,4.3107), (4.0542,4.2803), (4.0474,4.2526), (4.0415,4.2274), (4.0363,4.2046), (4.0318,4.1839), (4.0278,4.1651), (4.0244,4.1481), (4.0213,4.1328), (4.0187,4.1190), (4.0163,4.1066), (4.0143,4.0954), (4.0125,4.0853), (4.0109,4.0763), (4.0096,4.0682), (4.0084,4.0609), (4.0073,4.0543), (4.0064,4.0485), (4.0056,4.0432)} \fill[fFourBlue] \p circle (0.9pt);
  \filldraw[fill=fFourBlue, draw=white, line width=0.5pt] (4.8469,5.6487) circle (1.8pt);
  \filldraw[fill=fFourBlue, draw=white, line width=0.5pt] (4.7461,5.5611) circle (1.8pt);
  \draw[fFourBlue, line width=0.8pt] (3.91,3.91) -- (4.09,4.09) (3.91,4.09) -- (4.09,3.91);
  \filldraw[fill=black, draw=white, line width=0.6pt] (1,1) circle (2pt);
  \draw[black!70, line width=0.5pt] (0.25,0.25) rectangle (6,6);
  \foreach \t in {1,...,6} {
    \draw[black!70, line width=0.5pt] (\t,0.25) -- ++(0,0.1); \node[below, font=\footnotesize, inner sep=2pt] at (\t,0.25) {$\t$};
    \draw[black!70, line width=0.5pt] (0.25,\t) -- ++(0.1,0); \node[left, font=\footnotesize, inner sep=2pt] at (0.25,\t) {$\t$};
  }
  \node[anchor=base, inner sep=0pt] at ([yshift=-7.2pt]3.5,0.25) {$x_1$};
  \node[left, inner sep=2pt] at (0.25,3.5) {$x_2$};
  \node[below right, inner sep=2pt] at (1,1) {$x^*$};
  \node[below right, inner sep=1.5pt] at (6,6) {$c_0$};
  \node[above left, inner sep=2pt] at (4.7461,5.5611) {$c_8$};
  \node[left, inner sep=3pt] at (4,4) {$(4,4)$};
  \node at (5.78,4.6) {$\rev{D}$};
  \node[inner sep=1pt] at (1.25,5.76) {$\Vf=\bar\alpha$};
\end{tikzpicture}%
%
\vspace{-2mm}
\caption{State plane of the two-tank system. The orange region is the set \rev{$D\subseteq\Xf$ where $V_1>\Vf$}, the light blue box is $\{x\le c_8\}$, which contains $R_8$, and the dashed green curve is the level set $\Vf=\bar\alpha$. The blue dots are the states $c_N$ that full pump flow reaches from $c_0=(6,6)$. They tend to the blue cross at $(4,4)$, and of the two large blue dots, $c_7$ lies in $\rev{D}$ and $c_8$ does not. The gray line with black dots is the closed loop of MPC with $N=2$ from $c_0$ to $x^*$.}
\label{fig:case}
\end{figure}
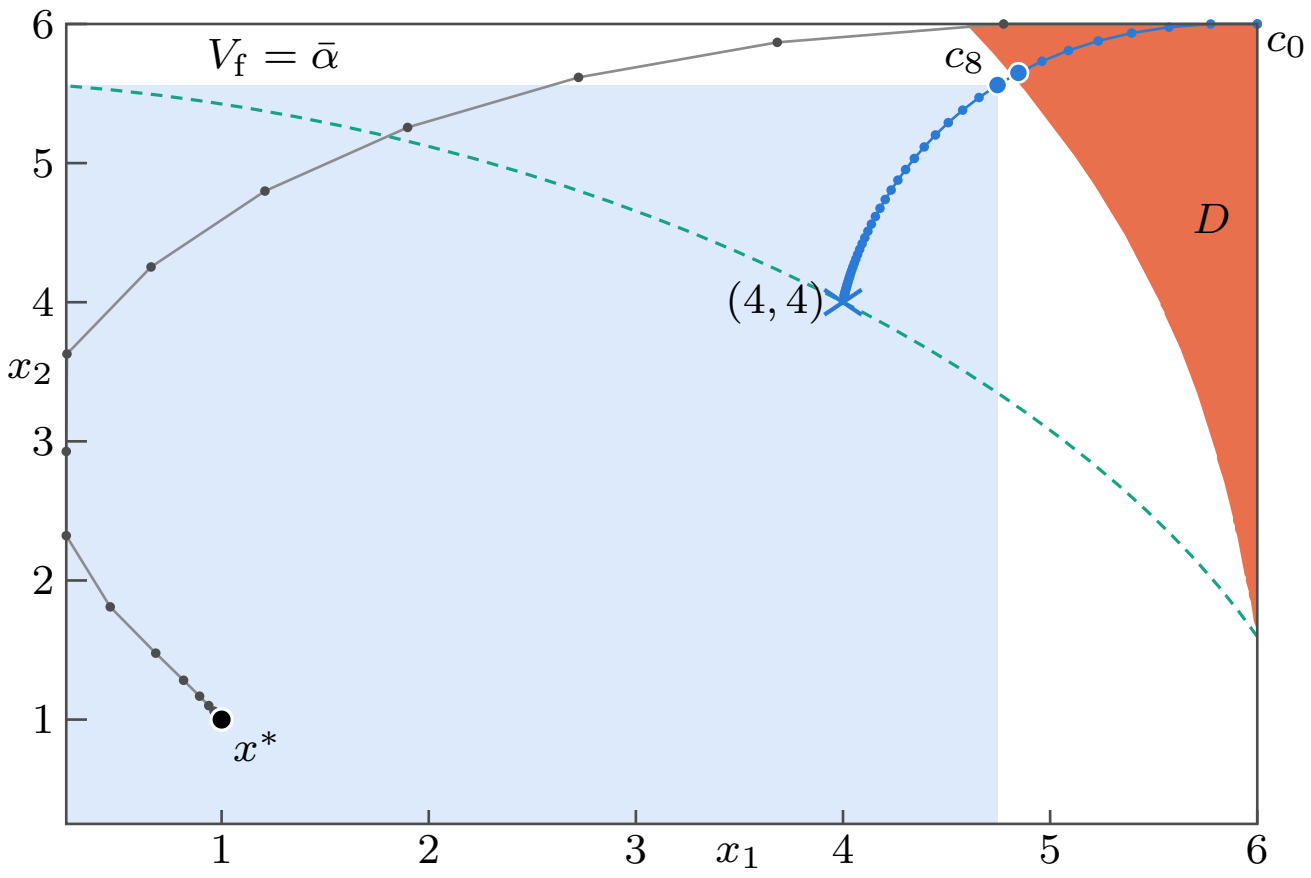

\rev{We apply} the exact conditions to MPC without a terminal constraint on which the CTC \rev{fails}. The levels $x=(x_1,x_2)$ of two cascaded tanks, whose outflows are proportional to the square roots of the levels, evolve as $x_1^+=x_1+\tfrac12\bigl(u-\sqrt{x_1}\bigr)$ and $x_2^+=x_2+\tfrac12\bigl(\sqrt{x_1}-\sqrt{x_2}\bigr)$, where $u\in U=[0,2]$ is the pump flow into the upper tank. We let \rev{$X=\RR^2$ (with $\sqrt s=0$ for $s<0$),} $Z=[\frac14,6]^2\times U$ and $\Xf=[\frac14,6]^2$, so the terminal state only has to satisfy the state constraints, and we regulate to $x^*=(1,1)$ and $u^*=1$ with $\ell(x,u)=|x-x^*|^2+\frac14(u-u^*)^2$ and $\Vf(x)=(x-x^*)^\top \rev{P_{\mathrm f}}(x-x^*)$, where $\rev{P_{\mathrm f}}$ is twice the LQR cost matrix of the linearization at $(x^*,u^*)$ with the weights of $\ell$. Every state in $\Xf$ has an input that keeps the next state in $\Xf$, so $X_N=\Xf$ and \rev{MPC is recursively feasible} at every horizon. Since $f$ is affine in $u$, $V_1$ has a closed form, \rev{which we evaluate numerically,} and on $Z$, $f$ is nondecreasing in $x$ and $u$. The CTC \rev{fails}. When the upper tank is nearly full, the pump is off, and the tanks do not drain fast enough to decrease $\Vf$ by the stage cost, so $V_1>\Vf$ on the set $\rev{D}$ of Fig.~\ref{fig:case}. \rev{With the terminal set $\Xf\cap\{\Vf\le\alpha\}$, the CTC holds} if and only if $\alpha\le\bar\alpha\approx84.6$, and \rev{for $\alpha=\bar\alpha$,} MPC with $N=2$ is infeasible on about $8\%$ of $\Xf$. The weak terminal condition holds from $N_T=8$ on. Let $c_0=(6,6)$ and $c_{N+1}=f(c_N,2)$, the states that full pump flow reaches from $c_0$. Since $f$ is nondecreasing, $R_N\subseteq\{x:x\le c_N\}$ and $c_N\in R_N$ for $N\ge1$. The pump cannot hold the levels above $4$, and $c_N$ leaves $\rev{D}$ at $N=8$, so $c_7\in \rev{D}\cap R_7$, whereas $\rev{D}$ does not meet $\{x\le c_8\}$ (Fig.~\ref{fig:case}). By Theorem~\ref{thm:t3}(c), $\WTC_N$ holds if and only if $N\ge8$, and by Theorem~\ref{thm:t2}(e) with $b=N$, keeping the whole \rev{remaining} plan and choosing only the appended input \rev{ensures} the descent of Theorem~\ref{thm:t2} if and only if $N\ge8$.

The \rev{feasible descent property} holds from $\rev{N_F}=2$ on. The property $\rev{F_1}$ is \rev{equivalent to} $\WTC_1$ and fails. For every $x\in\Xf$ with $x\le c_1$, the input $u$ that attains $V_1(x)$ leads to a state $y\notin \rev{D}$, so $V_2(x)\le\ell(x,u)+V_1(y)\le\ell(x,u)+\Vf(y)=V_1(x)$. Hence, $V_2\le V_1$ on $R$, and Theorem~\ref{thm:t3}(a) \rev{and (b) imply $F_N$} for every $N\ge2$. On $X$ the comparison fails, since $V_2(6,6)\rev{{}\approx{}}V_1(6,6)+0.52$. By Lemma~\ref{lem:ladder}(a), $\Lambda(1,1)$ implies every $\Lambda(a,b)$ with $a\ge2$, so $\beta(P)=(8,1,0,0,\dots)$, and $\Tset(P)$ has the shape of Fig.~\ref{fig:omega} with the bottom row filled from $N=8$ on. For $2\le N\le7$, MPC with \rev{$b-1$} committed inputs \rev{thus} descends if and only if $b\le N-1$ (Theorem~\ref{thm:t2}).

In closed loop from $(6,6)$, MPC with $N=1$ \rev{violates} the descent at the first step by $0.52$, whereas with $N=2$ the cost decreases by at least the stage cost at every step, and by Theorem~\ref{thm:t2}(b) the levels converge to $x^*$ from every initial state in $\Xf$, also \rev{for summable solver tolerances}. Thus, the CTC \rev{certifies} this MPC at no horizon, whereas the exact conditions certify it \rev{on $\Xf$ from $N=2$ on}.
\section{Conclusion}
\label{sec:conclusion}
This paper characterized exactly when \rev{the feasible descent property holds for} standard MPC and for MPC that commits \rev{to} inputs of its previous plan. \rev{The exact conditions belong to the horizon conditions, a family of sufficient conditions, and we determined all implications between them.} Every \rev{theoretical} result is proved in LeanMPC, \rev{to our knowledge} the first library \rev{dedicated to} MPC theory in \rev{Lean~4}. Its proofs were written by \rev{AI agents}, while the authors \rev{approved the statements} and \rev{Lean} checked every proof. In practice, an MPC researcher without fluency in Lean can thus obtain machine-checked proofs of new results by \rev{formulating} the statements and checking that \rev{they express} the intended claims.

\vspace{-1.5mm}

\bibliography{LeanMPC-refs}

\begin{thebibliography}{14}
\providecommand{\natexlab}[1]{#1}
\providecommand{\url}[1]{\texttt{#1}}
\providecommand{\urlprefix}{URL }
\expandafter\ifx\csname urlstyle\endcsname\relax
  \providecommand{\doi}[1]{doi:\discretionary{}{}{}#1}\else
  \providecommand{\doi}{doi:\discretionary{}{}{}\begingroup
  \urlstyle{rm}\Url}\fi

\bibitem[{Boccia et~al.(2014)Boccia, Grüne, and
  Worthmann}]{boccia2014stability}
Boccia, A., Grüne, L., and Worthmann, K. (2014).
\newblock Stability and feasibility of state constrained {MPC} without
  stabilizing terminal constraints.
\newblock \emph{Systems \& Control Letters}, 72, 14--21.

\bibitem[{Cohen et~al.(2020)Cohen, Feron, and Garoche}]{cohen2020verification}
Cohen, R., Feron, E., and Garoche, P.L. (2020).
\newblock Verification and validation of convex optimization algorithms for
  model predictive control.
\newblock \emph{Journal of Aerospace Information Systems}, 17(5), 257--270.

\bibitem[{de~Moura and Ullrich(2021)}]{demoura2021lean}
de~Moura, L. and Ullrich, S. (2021).
\newblock The {Lean} 4 theorem prover and programming language.
\newblock In \emph{Automated Deduction -- CADE 28}, 625--635. Springer, Cham.

\bibitem[{Findeisen and Allgöwer(2004)}]{findeisen2004computational}
Findeisen, R. and Allgöwer, F. (2004).
\newblock Computational delay in nonlinear model predictive control.
\newblock \emph{IFAC Proceedings Volumes}, 37(1), 427--432.

\bibitem[{Gr{\"u}ne and Pannek(2017)}]{grune2017nonlinear}
Gr{\"u}ne, L. and Pannek, J. (2017).
\newblock \emph{Nonlinear Model Predictive Control: Theory and Algorithms}.
\newblock Springer, Cham, 2nd edition.

\bibitem[{Gr{\"u}ne and Rantzer(2008)}]{grune2008infinite}
Gr{\"u}ne, L. and Rantzer, A. (2008).
\newblock On the infinite horizon performance of receding horizon controllers.
\newblock \emph{IEEE Transactions on Automatic Control}, 53(9), 2100--2111.

\bibitem[{Helsel(2026)}]{helsel2026ctrl}
Helsel, M. (2026).
\newblock ctrl ({Lean 4} library).
\newblock \url{https://github.com/IamMikeHelsel/ctrl}.

\bibitem[{Kerrigan(2000)}]{kerrigan2000robust}
Kerrigan, E.C. (2000).
\newblock \emph{Robust Constraint Satisfaction: Invariant Sets and Predictive
  Control}.
\newblock Ph.D. thesis, University of Cambridge (United Kingdom).

\bibitem[{Löfberg(2012)}]{lofberg2012oops}
Löfberg, J. (2012).
\newblock Oops! {I} cannot do it again: Testing for recursive feasibility in
  {MPC}.
\newblock \emph{Automatica}, 48(3), 550--555.

\bibitem[{Mayne et~al.(2000)Mayne, Rawlings, Rao, and
  Scokaert}]{mayne2000constrained}
Mayne, D.Q., Rawlings, J.B., Rao, C.V., and Scokaert, P.O.M. (2000).
\newblock Constrained model predictive control: Stability and optimality.
\newblock \emph{Automatica}, 36(6), 789--814.

\bibitem[{Primbs and Nevistić(2000)}]{primbs2000feasibility}
Primbs, J.A. and Nevistić, V. (2000).
\newblock Feasibility and stability of constrained finite receding horizon
  control.
\newblock \emph{Automatica}, 36(7), 965--971.

\bibitem[{Rawlings et~al.(2020)Rawlings, Mayne, and Diehl}]{rawlings2017model}
Rawlings, J.B., Mayne, D.Q., and Diehl, M.M. (2020).
\newblock \emph{Model Predictive Control: Theory, Computation, and Design}.
\newblock Nob Hill Publishing, Santa Barbara, CA, 2nd edition.

\bibitem[{Scokaert et~al.(1999)Scokaert, Mayne, and
  Rawlings}]{scokaert1999suboptimal}
Scokaert, P.O.M., Mayne, D.Q., and Rawlings, J.B. (1999).
\newblock Suboptimal model predictive control (feasibility implies stability).
\newblock \emph{IEEE Transactions on Automatic Control}, 44(3), 648--654.

\bibitem[{{The mathlib Community}(2020)}]{mathlib2020}
{The mathlib Community} (2020).
\newblock The {Lean} mathematical library.
\newblock In \emph{Proc. 9th ACM SIGPLAN Int. Conf. Certified Programs and
  Proofs}, 367–381. ACM, New York.

\end{thebibliography}

\end{document}